\documentclass[11pt]{elsarticle}
 
\usepackage{hyperref}

\usepackage{calrsfs,amsmath,amssymb,graphicx,array,accents,figlatex,epsfig}
\usepackage{setspace,wrapfig,colortbl,marvosym, bbm, stmaryrd,centernot, color,upgreek}
\usepackage{amsfonts}
\usepackage{epstopdf}
\usepackage{booktabs}
\usepackage{adjustbox}
\usepackage{multirow}
\usepackage{mathrsfs}
\usepackage{algorithm}
\usepackage{algpseudocode}
\usepackage{algorithm,algcompatible,amsthm}
\usepackage{graphicx}
\usepackage{dcolumn}
\usepackage{caption}
\usepackage{graphicx}
\usepackage{tikz}
\usetikzlibrary{positioning, arrows.meta, calc, fit}

\usepackage[T1]{fontenc}
\usepackage{ae,aecompl}

\usepackage{fancyhdr}

\usepackage{etoolbox} 
\usepackage{natbib} 
\usepackage{blindtext}  
\usepackage{enumitem}

\ifpdf
  \DeclareGraphicsExtensions{.eps,.pdf,.png,.jpg}
\else
  \DeclareGraphicsExtensions{.eps}
\fi

\usepackage{enumitem}
\setlist[enumerate]{leftmargin=.5in}
\setlist[itemize]{leftmargin=.5in}

\newtheorem{rem}{Remark}

\newlength{\kaka}

\newcommand{\ahref}[2]{}

\newcommand{\obs}{^{\text{obs}}}

\DeclareMathAlphabet{\mathsfbf}{\encodingdefault}{\sfdefault}{bx}{n}

\newcommand{\beq}{\begin{equation}}
\newcommand{\eeq}{\end{equation}}
\newcommand{\lb}{\label}

\newcommand{\bea}{\begin{eqnarray}}
\newcommand{\eea}{\end{eqnarray}}
\newcommand{\bxr}{\begin{array}}
\newcommand{\exr}{\end{array}}

\newcommand\exs{\hspace*{0.4mm}}

\newcommand{\bK} {\boldsymbol{K}}

\newcommand{\by} {\boldsymbol{y}}

\newcommand{\bzero}{\boldsymbol{0}}

\newcommand{\bxi} {\boldsymbol{\xi}}

\begin{document}

\begin{frontmatter}

\title{BIE-guided Fourier neural operators for targeted subsurface inference from surface measurements}

\author{Fatemeh Pourahmadian$^{1,2}$\corref{cor1}} 
\author{Yang Xu$^1$}

\address{\vspace*{1.25mm}$^1$ Department of Civil, Environmental \& Architectural Engineering, University of Colorado Boulder, USA} 
\address{\vspace*{-1mm}$^2$ Department of Applied Mathematics, University of Colorado Boulder, USA}
\cortext[cor1]{Corresponding author: tel. 303-492-2027, email {\tt fatemeh.pourahmadian@colorado.edu}}

\begin{abstract}

Many applications call for assessing the mechanical state of a localized
subsurface target rather than recovering material properties of the entire
domain. For a target of known support, we develop a
boundary-integral-equation (BIE)-guided operator-learning framework that
reconstructs the interior elastodynamic fields needed to characterize that
target from remote surface measurements. The underlying integral representation
separates background wave propagation from the target-dependent interior
response and identifies a common map from interior fields to surface
measurements. Direct inversion of this map is inherently unstable, even when
the corresponding physical interior response is uniquely determined. To place
the learned inverse on a rigorous footing, we restrict the recovery to
physically admissible interior fields and establish conditions under which a
single inverse map is well defined across material configurations. When the
admissible family is identifiable and compact, the observation map admits a
continuous inverse on that family, providing a mathematically well-defined
operator for approximation by a single Fourier neural operator.

To evaluate the framework, we consider a two-dimensional benchmark with fixed
target geometry and varying material properties, using single-sided surface
measurements to reconstruct six contrast-weighted interior fields. Entire
material configurations, together with their associated source excitations,
are withheld from training so that the test set probes generalization to
material configurations not encountered during training. The learned operator
successfully recovers the spatial distributions of the interior fields across
these held-out configurations, demonstrating the feasibility of the proposed
surface-to-interior reconstruction strategy. These reconstructed fields provide
the intermediate information needed for subsequent material characterization
of the target.

\end{abstract}


\end{frontmatter}


\section{Introduction}
Imaging and characterization of subsurface structures are important across a
broad range of science and engineering applications~\cite{Yilmaz2001,
Virieux2009,kim2023(2)}. In geophysics, seismic measurements are used to probe the Earth's interior
for applications including natural-resource exploration, geo-energy systems,
and earthquake-hazard assessment~\cite{puel2024,cui2023,jara2021,
rawlinson2014seismic,shapi2015}. In nondestructive evaluation and structural health monitoring, ultrasonic and
vibration-based methods are employed to assess internal features in
safety-critical structures and additively manufactured
components~\cite{helal2015non,hsu2013non,honarvar2020review,cant2022,
farrar2007introduction}. Similarly, ultrasound-based methods are widely used
for non-invasive medical imaging of structures and abnormalities within
tissue~\cite{szabo2013diagnostic,tanter2014ultrafast}. Across these
applications, a common challenge is to infer inaccessible interior structure
and material information from measurements collected on an accessible
boundary.

Over the past decades, a variety of approaches have been developed for
subsurface reconstruction from surface or subsurface measurements~
\cite{aki2002,Yilmaz2001,rose2002,shapi2015,ensm2024}. Early methods in
geophysics often relied on high-frequency ray approximations~
\cite{Aki1977}. For example, travel-time tomography uses measured wave-arrival
times to infer the subsurface wave-speed distribution. Within a ray-theoretic
description, the measured travel times are related to propagation paths
through the medium and inverted to recover large-scale velocity structure.
Although such methods are robust and computationally efficient, they
primarily resolve smoothly varying features and have limited sensitivity to
smaller-scale structures that produce only weak perturbations in the measured
arrival times.

To obtain higher-resolution images, migration techniques were developed to
exploit a larger portion of the measured wavefield, particularly reflected and
scattered arrivals. Migration may be viewed as a physics-based backprojection
that focuses recorded wave energy into the subsurface to construct an image of
reflectivity or material contrasts. Classical implementations include
Kirchhoff migration, which backprojects seismic traces along diffraction
paths, and wave-equation migration, which numerically extrapolates recorded
wavefields into the subsurface to focus scattered energy at reflecting
interfaces~\cite{Yilmaz2001}. Migration and related linearized imaging methods
are commonly interpreted within a single-scattering or Born-type
approximation, in which the measured scattered field is related linearly to
perturbations in the background medium~\cite{Bleistein1987}. This
linearization enables computationally efficient imaging and has been highly
successful in applications such as seismic reflection imaging. Its accuracy,
however, may deteriorate when material contrasts are strong or multiple
scattering and other nonlinear wave interactions become significant.

The need for quantitative subsurface reconstruction led to the development of
full waveform inversion (FWI), introduced in the 1980s as a nonlinear,
iterative approach for inferring material properties from measured
wavefields~\cite{Tarantola1984}. In FWI, wave propagation is repeatedly solved
for a trial subsurface model, which is updated by minimizing the discrepancy
between measured and simulated waveforms, typically through gradient-based
optimization. By exploiting waveform information contained in both amplitudes
and phases, FWI can achieve substantially higher resolution than
travel-time-based approaches and, under favorable conditions, resolve features
at subwavelength scales~\cite{Virieux2009}. It has consequently become an
important tool for recovering wave-speed and elastic-property distributions in
geophysical and other wave-based inverse problems.

Despite these capabilities, FWI remains computationally demanding because the
inverse problem is solved iteratively, requiring repeated forward and adjoint
wave simulations as the subsurface model is updated. Its nonlinear
optimization may also require careful initialization and multiscale strategies,
particularly in challenging wave-propagation settings~\cite{Virieux2009}.
These considerations have motivated growing interest in computational
approaches that can approximate waveform-based inverse mappings more directly
once suitable training or prior information is available.

In parallel with advances in conventional waveform inversion, data-driven
approaches have emerged as a means of approximating inverse mappings directly
from measured wavefields. In this setting, the inversion problem is posed as a
supervised learning task in which measured data, such as seismic or ultrasonic
waveforms~\cite{zarei2024laser,drinkwater2006ultrasonic}, are paired with the
corresponding subsurface models. For example, convolutional neural networks
have been trained to map recorded waveforms directly to subsurface velocity
distributions~\cite{ArayaPolo2018,Wu2019}. Once trained, such models can
evaluate the learned inverse map without solving a new iterative optimization
problem for each measurement. Their predictive accuracy, however, generally
depends on how well the training data represent the material, geometric, and
acquisition conditions encountered at inference. This has motivated increasing
effort to incorporate governing physics and problem structure more explicitly
into learned inverse models~\cite{Herrmann2023CMAME}.

Physics-Informed Neural Networks (PINNs) provide another route for combining
governing physics with machine learning in forward and inverse
problems~\cite{Raissi2019,Karniadakis2021,Haghighat2021CMAME,
Kharazmi2021CMAME,Yu2022CMAME}. In a PINN, the network is trained to satisfy the governing
partial differential equations, typically by incorporating the corresponding
residuals together with available data and boundary conditions into the loss
function. Related multi-fidelity physics-informed formulations have also been developed
to combine information from models or data of differing
fidelity~\cite{Meng2020CMAME}. In wave-propagation problems, the network may represent the wavefield
as a function of space and time or frequency, while unknown material
parameters can be introduced as additional trainable quantities in an inverse
formulation. This approach can reduce reliance on labeled solution data and
provides a flexible mechanism for incorporating physical constraints and
sparsely sampled observations. For inverse problems, however, the resulting
optimization is generally carried out for a particular measurement or problem
instance. This has motivated complementary approaches that instead seek to
learn reusable mappings between families of input and output fields.

Neural operator learning has recently emerged as a framework for approximating
maps between function spaces rather than mappings tied to a particular
finite-dimensional discretization~\cite{Kovachki2023}. Once trained over a
family of problems, a neural operator can evaluate the learned map for new
instances from the same admissible family without solving a new optimization
problem. Several architectures have been developed for this purpose. The
Fourier Neural Operator (FNO), in particular, represents nonlocal interactions
through learned spectral transformations in Fourier space, combined with local
transformations in the physical representation~\cite{Li2021}. Alternative
operator-learning architectures include DeepONet, which combines separate
representations of the input function and output coordinates~\cite{Lu2021},
and attention-based formulations such as the Galerkin
Transformer~\cite{Cao2021}. These approaches have shown strong performance in
the approximation of parameterized PDE solution operators, including
Navier--Stokes and Darcy-flow problems~\cite{Li2021,Lu2021,Kovachki2023,Lu2022CMAME}. Neural-operator architectures have also begun to be explored directly for
inverse wave problems, including Fourier-enhanced DeepONet formulations for
full waveform inversion~\cite{zhu2023}.

Related developments in wave physics have sought to reconstruct or focus
wavefields within inaccessible regions through Green's-function retrieval and
Marchenko-type representations~\cite{brog2014(2),Snieder2007greens,wape2021},
while data-driven approaches to learning PDE Green's functions have also been
explored~\cite{boulle2022}.

For inverse wave problems, however, the central issue is not only how to
approximate an operator efficiently, but also how to identify a physically
meaningful inverse map that remains well defined over the admissible family of
subsurface configurations. This question is particularly important when the
underlying forward operator is compact and the unrestricted inverse problem is
ill posed.

In this work, we consider a targeted approach to subsurface
characterization. Rather than seeking to recover distributed material
properties throughout the entire subsurface domain, as is typical in
full waveform inversion, we assume that one or more localized regions
of interest have first been identified geometrically from accessible
measurements. This is particularly natural in applications where the primary
objective is not to reconstruct the entire medium, but to interrogate the
mechanical state of a localized region of interest, such as a designed
heterogeneous or functionally graded region in an additively manufactured
component whose realized properties must be verified against design, a
reservoir or stimulated zone in a geo-energy system whose mechanical state
evolves during operation, or a localized tissue region whose stiffness or
mechanical contrast provides diagnostic information. Depending on the sensing modality, prior geometric reconstruction may be
performed using conventional array imaging~\cite{budyn2021,budyn2020use},
sampling-based imaging indicators~\cite{colton1998,Fiora2008,cakoni2022,
liu2023}, the factorization method~\cite{kirs2007}, or related non-iterative
inverse-scattering techniques~\cite{Pourahmadian2017}. For repeated monitoring, differential imaging strategies can further identify
changes localized within complex or incompletely known
backgrounds~\cite{Audi2015,Pourahmadian2021,pour2020}. Once the support of the target feature is
known, the characterization problem can be restricted to that region.

This targeted setting suggests a two-stage strategy for mechanical
characterization. First, spatially resolved interior field information is
reconstructed over the identified target support from remote boundary
measurements. Second, the reconstructed fields are used to infer the material
or constitutive properties of the target region. Full-field material
characterization from interior wave information has been explored through
approaches such as~\cite{xu2023}. The present work focuses on the intermediate
surface-to-interior reconstruction step, which bridges prior geometric
localization and subsequent material characterization.

To formulate this surface-to-interior inverse problem, we use the
elastodynamic boundary-integral representation to separate propagation through
the known background from the inclusion-dependent generation of interior
contrast sources~\cite{Bon1999}. Rather than treating the unknown interior
quantities as arbitrary volume fields, we characterize them as
solution-generated physical contrast sources associated with admissible
interior wavefields. Under appropriate continuation and nonresonance
assumptions, the resulting volume-to-surface observation operator is compact,
injective, and has dense range for each fixed material configuration, so that
its inverse is unique but generally unbounded. We then consider learning
across material configurations and show that, when the pooled admissible
source family is identifiable and compact, the observation operator admits a
continuous restricted inverse on that family. This restricted inverse is the
map approximated here by a Fourier Neural Operator (FNO). 

The framework is evaluated on a two-dimensional elastodynamic benchmark with
a fixed target geometry and varying inclusion properties, where the learned
operator reconstructs six contrast-weighted interior fields for material
configurations withheld from training within the prescribed parameter family.
The numerical study is intended as a controlled proof of concept for the
proposed theoretical and operator-learning framework; extensions to
heterogeneous target regions, broader sensing and geometric configurations,
and subsequent material-property recovery are reserved for future work.

This paper is organized as follows. Section~\ref{PS} formulates the targeted
surface-to-interior inverse problem. Section~\ref{Mtd} develops the
boundary-integral and operator-theoretic foundation of the proposed approach.
Section~\ref{MP} introduces the representative elastodynamic model problem and
data-generation setup. Section~\ref{IR} presents the FNO implementation,
training procedure, and reconstruction results. The findings, limitations, and
future directions are discussed in Section~\ref{DC}, followed by concluding
remarks in Section~\ref{CC}.

\section{Problem Statement}\lb{PS}

Let \(\mathscr{B}\subset\mathbb{R}^3\) denote an elastic domain enclosed by the
external boundary \(\partial\mathscr{B}\), and let
\(\mathscr{D}_{\kappa}\subset\mathscr{B}\) denote the support of a localized
inhomogeneity, where \(\kappa=1,2,\ldots\) indexes the material configuration.
The background medium is assumed known and is characterized by the density
\(\rho=\rho(\boldsymbol{\xi})\) and fourth-order elasticity tensor
\(\boldsymbol{C}=\boldsymbol{C}(\boldsymbol{\xi})\). The inclusion is
characterized by the generally unknown density
\(\rho_{\kappa}=\rho_{\kappa}(\boldsymbol{y})\) and elasticity tensor
\(\boldsymbol{C}_{\kappa}=\boldsymbol{C}_{\kappa}(\boldsymbol{y})\).

The domain is excited by time-harmonic sources of angular frequency \(\omega\)
applied over an incident boundary patch
\(S^{\mathrm{inc}}\subset\partial\mathscr{B}\), while the resulting displacement
field \(\boldsymbol{u}^{\kappa}\) is measured over an observation patch
\(S^{\mathrm{obs}}\subset\partial\mathscr{B}\). The wave motion is governed by
the time-harmonic Navier equations. In the operator analysis and numerical
benchmark considered below, the excitation and observation apertures are
co-located, so that \(S^{\mathrm{inc}}=S^{\mathrm{obs}}\). For the
cross-configuration analysis below, the background medium, target support,
probing frequency, and sensing geometry are held fixed, with
\(\mathscr{D}_{\kappa}=\mathscr{D}\), while \(\kappa\) indexes variations in
the inclusion material properties.

Given the measured waveforms and the known background, we assume that the
support \(\mathscr{D}_{\kappa}\) has first been identified by a suitable
geometric imaging procedure. This may be achieved using conventional or
sampling-based imaging methods~\cite{budyn2021,budyn2020use,honarvar2020review,
cakoni2022,liu2023,Audi2015,Pourahmadian2021,pour2020} without prior knowledge
of the inclusion material properties. The present study then addresses the
subsequent surface-to-interior inverse problem: given the recovered target
support and the measured scattered wavefield, reconstruct the corresponding
contrast-weighted interior fields over \(\mathscr{D}_{\kappa}\). These
reconstructed fields may in turn be used in a subsequent material
characterization step, for example through full-field inversion or neural
elastography approaches such as~\cite{xu2023}.

\section{Theoretical Foundation of the Surface-to-Interior Inverse}\label{Mtd}

The idea is rooted in the potential theory and elastodynamic boundary integral equations (BIE) based on Betti's reciprocal theorem~\cite{Bon1999}. This formulation provides a rigorous map that explicitly relates the measured surface displacement fields to the interior wavefields via the background's Green tensors and property contrasts~\cite{Bon1999}. It should be noted that the Green tensors in most subsurface scenarios are not available in closed form and their numerical calculation is often quite expensive and involves uncertainties especially in the high-frequency regime.Let \(\boldsymbol{u}^{f}\) represent the free displacement field, i.e., the background response in the same excitation and sensing configuration that may be directly measured in a reference configuration. We define the scattered field as \(\boldsymbol{v}^{\kappa} := \boldsymbol{u}^{\kappa} - \boldsymbol{u}^{f}\). By applying the reciprocal theorem, one may show that the scattered field over the observation surface \(S\obs\) admits the following volume integral representation~\cite{Pourahmadian2021}:
\begin{equation}
\frac{1}{2} \boldsymbol{v}^{\kappa}(\boldsymbol{\xi}) \,=
\int_{\mathscr{D}_{\kappa}} \Big{\lbrace}
[\exs\rho_{\kappa} - \rho\exs](\boldsymbol{y}) \omega^2 \boldsymbol{w}^{\kappa}(\boldsymbol{y}) \cdot \boldsymbol{G}(\boldsymbol{\xi}, \boldsymbol{y})
- \nabla_{\boldsymbol{y}} \boldsymbol{G}(\boldsymbol{\xi}, \boldsymbol{y}) :
[\exs\boldsymbol{C}_{\kappa} - \boldsymbol{C}\exs](\boldsymbol{y}) : \nabla \boldsymbol{w}^{\kappa}(\boldsymbol{y})
\Big{\rbrace} \, \mathrm{d}V_{\boldsymbol{y}}.
\label{eq:BIE}
\end{equation}

Here, \(\boldsymbol{w}^{\kappa}\) represents the total displacement field over the inclusion support \(\mathscr{D}_{\kappa}\), while \(\boldsymbol{G}(\boldsymbol{\xi}, \boldsymbol{y})\) stands for the Green's displacement tensor satisfying
\begin{equation}
\begin{aligned}
\nabla_{\boldsymbol{y}} \cdot [\boldsymbol{C}(\boldsymbol{y}) : \nabla_{\boldsymbol{y}} \boldsymbol{G}](\boldsymbol{\xi}, \boldsymbol{y})
+ \rho(\boldsymbol{y}) \omega^2 \boldsymbol{G}(\boldsymbol{\xi}, \boldsymbol{y})
+ \delta(\boldsymbol{y} - \boldsymbol{\xi}) \boldsymbol{I}_{3 \times 3} &= \bzero, &\quad \boldsymbol{y} \in \mathscr{B} \setminus \{\boldsymbol{\xi}\}, \\*[1mm]
\boldsymbol{n} \cdot \boldsymbol{C}(\boldsymbol{y}) : \nabla_{\boldsymbol{y}} \boldsymbol{G}(\boldsymbol{\xi}, \boldsymbol{y}) &= \bzero, &\quad \boldsymbol{y} \in \partial \mathscr{B}.
\end{aligned}
\label{eq:green}
\end{equation}
wherein \(\boldsymbol{G}(\boldsymbol{\xi}, \boldsymbol{y})\) represents the displacement field recorded at location \(\boldsymbol{y}\) due to a unit point force applied at \(\boldsymbol{\xi}\), encoding the Green's solution of the background domain. For brevity, Eq.~\eqref{eq:green} assumes a traction-free condition on $\partial\mathscr{B}$. However, for any boundary operator prescribed on $\partial\mathscr{B}$, Eq.~\eqref{eq:BIE} remains valid provided the Green's tensor $\boldsymbol{G}(\boldsymbol{\xi},\boldsymbol{y})$ satisfies that operator on $\partial\mathscr{B}$. The volume integrals in Eq.~\eqref{eq:BIE} arise due to the presence of volumetric interior contrasts in material properties that act as effective sources of scattering in the subsurface. For clarity and future reference, a summary of symbols is provided in Table~\ref{tab:notation}.

\begin{table}[ht]
\centering
\caption{Summary of principal symbols used in the formulation and operator analysis.}
\vspace*{-1mm}
\label{tab:notation}
\begin{tabular}{ll}
\hline
\textbf{Symbol} & \textbf{Description} \\
\hline
$\mathscr B$
& subsurface domain \\

$\partial\mathscr B$
& external boundary of the domain \\

$\mathscr D_\kappa$
& support of the inclusion for material configuration $\kappa$ \\

$S^{\mathrm{obs}}$
& incident/observation boundary patch used in the operator analysis \\

$\kappa$
& index of the inclusion material configuration \\

$\rho$, $\rho_\kappa$
& background and inclusion mass densities, respectively \\

$\boldsymbol C$, $\boldsymbol C_\kappa$
& background and inclusion fourth-order elasticity tensors, respectively \\

$\boldsymbol u^f$
& free displacement field in the background configuration \\

$\boldsymbol u^\kappa$
& total displacement field for material configuration $\kappa$ \\

$\boldsymbol v^\kappa$
& scattered displacement field,
  $\boldsymbol v^\kappa=\boldsymbol u^\kappa-\boldsymbol u^f$ \\

$\boldsymbol w^\kappa$
& restriction of the total displacement field to $\mathscr D_\kappa$ \\

$\boldsymbol f$
& admissible external boundary traction on $S^{\mathrm{obs}}$ \\

$\boldsymbol G(\boldsymbol\xi,\boldsymbol y)$
& background Green's displacement tensor \\

$\boldsymbol K(\boldsymbol\xi,\boldsymbol y)$
& background volume-to-surface kernel associated with Eq.~\eqref{eq:BIE} \\

$\mathcal H^\kappa$
& $H^1$-closure of solution-generated interior displacement fields \\

$\boldsymbol{\mathsf x}^\kappa[\boldsymbol w]$
& contrast source generated by an interior field $\boldsymbol w$ \\

$X^\kappa$
& solution-generated physical contrast-source space for configuration $\kappa$ \\

$Y$
& observation space, $L^2(S^{\mathrm{obs}})^3$ \\

$F$
& background volume-to-surface observation operator,
  $F:X^\kappa\to Y$ \\

$\Lambda^\kappa$
& boundary scattered-response operator for configuration $\kappa$ \\

$\mathfrak K$
& admissible pooled family of physical contrast sources across configurations \\

$\boldsymbol n$
& outward unit normal \\

$\delta(\cdot)$
& Dirac delta distribution \\

$\omega$
& angular frequency \\

$\boldsymbol I_{3\times3}$
& second-order identity tensor \\
\hline
\end{tabular}
\end{table}

Equation~\eqref{eq:BIE} provides a physical and mathematically rigorous description of the scattered-field measurements on $S\obs$ in terms of the interior total field and material contrasts over $\mathscr{D}_{\kappa}$. In particular, Eq.~\eqref{eq:BIE} exposes the nonlocal operator structure of
the scattering relation and thereby motivates an operator-learning formulation of the inverse problem. To make the domain of this forward map precise, however, the contrast terms in~\eqref{eq:BIE} must be treated as solution-generated sources rather than as independent $L^2$ fields.

\paragraph{Geometric assumptions}
The following premises are used for the analysis of operators in this section.
\begin{enumerate}
\item[(A1)] $\mathscr{B}$ is a bounded Lipschitz domain, $\mathscr{D}_{\kappa} \subset \mathscr{B}$ is a Lipschitz subdomain, $\mathscr{B}\setminus\overline{\mathscr{D}_{\kappa}}$ is connected, and $S^{\mathrm{obs}}$ is a relatively open boundary patch with
$\operatorname{dist}(\overline{\mathscr{D}_{\kappa}},S^{\mathrm{obs}})>0$.
The kernels $\boldsymbol{G}$ and $\nabla_{\boldsymbol{y}}\boldsymbol{G}$ entering
\eqref{eq:BIE} belong to $L^2(S^{\mathrm{obs}} \times \mathscr{D}_{\kappa})$ componentwise.
\item[(A2)] The background and inclusion configurations considered are linear, lossless, and reciprocal, with real bounded positive densities and bounded elasticity tensors that are symmetric and uniformly positive on symmetric strains. The inclusion is perfectly bonded to the background. There are no applied body forces in $\mathscr{D}_{\kappa}$.
\item[(A3)] The probing frequency $\omega\!>\!0$ is selected such that the forward boundary-value problems governing the free, total, and scattered fields are well posed for every inclusion material configuration $\kappa$ considered.
\item[(A4)] The incident and observation surfaces here are the same set $S^{\mathrm{obs}}$, and all displacement components are observed. Distinct apertures, partial-component observations, or dissipative media require the appropriate adjoint boundary problem rather than the self-adjoint argument used below.
\end{enumerate}

\paragraph{Solution-generated source space}
Fix a material configuration $\kappa$. For an admissible external traction
$\boldsymbol f\in L^2(S^{\mathrm{obs}})^3$ (extended by zero on the remainder
of the exterior boundary), let $\boldsymbol w^{\kappa}[\boldsymbol f]$ denote
the restriction to $\mathscr D_\kappa$ of the corresponding total field. We
write
\begin{equation}
\mathcal H^{\kappa}
:=\overline{\left\{
\boldsymbol w^{\kappa}[\boldsymbol f]:
\boldsymbol f\in L^2(S^{\mathrm{obs}})^3
\right\}}^{\,H^1(\mathscr D_\kappa)^3}.
\label{eq:physicalfields}
\end{equation}
By (A2)--(A3), every $\boldsymbol w\in\mathcal H^{\kappa}$ is an interior weak solution of
\[
\nabla\!\cdot\!\big(\boldsymbol C_\kappa:\nabla\boldsymbol w\big)
+\rho_\kappa\omega^2\boldsymbol w=\boldsymbol 0
\qquad\text{in }\mathscr D_\kappa .
\]
The physical input to the volume-to-surface scattering map is therefore not an arbitrary pair of volume fields, but the contrast source generated by one such total field. Specifically, define
\begin{equation}
\boldsymbol{\mathsf x}^{\kappa}[\boldsymbol w]
:=
\left[
(\rho_\kappa-\rho)\omega^2\boldsymbol w,
-\,(\boldsymbol C_\kappa-\boldsymbol C):\nabla\boldsymbol w
\right],
\qquad
X^{\kappa}
:=\left\{
\boldsymbol{\mathsf x}^{\kappa}[\boldsymbol w]:
\boldsymbol w\in\mathcal H^{\kappa}
\right\}.
\label{eq:physicalsource}
\end{equation}
Let
\[
Y:=L^2(S^{\mathrm{obs}})^3.
\]
For the fixed configuration $\kappa$, the forward observation operator is
\begin{equation}
F:X^{\kappa}\longrightarrow Y,
\qquad
F\boldsymbol{\mathsf x}^{\kappa}[\boldsymbol w]
:=\boldsymbol v^{\kappa}\big|_{S^{\mathrm{obs}}}.
\label{eq:FO}
\end{equation}
Its action is given by the background volume representation~\eqref{eq:BIE}. Equivalently, with the prefactor in~\eqref{eq:BIE} absorbed into $F$, the associated kernel is
\begin{equation}
\bK(\bxi,\by) ~=~ \begin{bmatrix}
 \boldsymbol{G}(\bxi,\by) \exs\cdot & \bzero \\
\bzero & \nabla_{\boldsymbol{y}} \boldsymbol{G}(\bxi,\by) \! :
\end{bmatrix}, \qquad \bxi \in S\obs, \,\, \by \in {\mathscr{D}_{\kappa}}.
\label{eq:BIEkernel}
\end{equation}
Hence the integral kernel is determined entirely by the known background,
the fixed inclusion support, and the sensing geometry. The material
configuration enters only through the solution-generated input
$\boldsymbol{\mathsf x}^{\kappa}$. Consequently, the same observation
operator $F$ applies to all material configurations considered.

\paragraph{Continuation and transmission nonresonance}
For the injectivity arguments below, we additionally invoke the unique-continuation properties of the background elastodynamic equation. Specifically, an interior background solution that vanishes on an open set is assumed to vanish throughout the corresponding connected region, and a background solution in $\mathscr B\setminus\overline{\mathscr D_\kappa}$ with vanishing displacement and traction on the open patch $S^{\mathrm{obs}}$ is assumed to vanish throughout $\mathscr B\setminus\overline{\mathscr D_\kappa}$. 

To obtain uniqueness on the physical source space, assume in addition that
$\omega$ is not an interior transmission eigenfrequency for the
background--inclusion pair associated with configuration $\kappa$; namely,
\begin{equation}
\left\{
\begin{aligned}
\nabla\!\cdot\!\big(\boldsymbol C_\kappa:\nabla\boldsymbol w\big)
 +\rho_\kappa\omega^2\boldsymbol w&=\boldsymbol 0
&&\text{in }\mathscr D_\kappa,\\
\nabla\!\cdot\!\big(\boldsymbol C:\nabla\boldsymbol u\big)
 +\rho\omega^2\boldsymbol u&=\boldsymbol 0
&&\text{in }\mathscr D_\kappa,\\
\boldsymbol w-\boldsymbol u&=\boldsymbol 0
&&\text{on }\partial\mathscr D_\kappa,\\
\boldsymbol n\!\cdot\!\boldsymbol C_\kappa:\nabla\boldsymbol w
-\boldsymbol n\!\cdot\!\boldsymbol C:\nabla\boldsymbol u&=\boldsymbol 0
&&\text{on }\partial\mathscr D_\kappa
\end{aligned}
\right.
\label{eq:ITP}
\end{equation}
has only the trivial solution. 

Under the continuation premise above and~\eqref{eq:ITP}, the parametrization
$\boldsymbol w\mapsto\boldsymbol{\mathsf x}^{\kappa}[\boldsymbol w]$ is one-to-one on $\mathcal H^{\kappa}$. Accordingly, $X^{\kappa}$ is equipped with the solution-induced norm
\begin{equation}
\big\|\boldsymbol{\mathsf x}^{\kappa}[\boldsymbol w]\big\|_{X^{\kappa}}
:=\|\boldsymbol w\|_{H^1(\mathscr D_\kappa)^3},
\label{eq:source-norm}
\end{equation}
which makes $X^{\kappa}$ a Hilbert space. This norm is used for the continuum operator analysis below and is not identified with the numerical loss used for network training.

\paragraph{Properties of the observation operator}
Under (A1)--(A4), the continuation premise above, and the transmission condition~\eqref{eq:ITP}, the operator $F:X^{\kappa}\to Y$ is compact, injective, and has dense range.

\emph{Compactness.}
By (A1), the background kernels in~\eqref{eq:BIE} are square-integrable on
$S^{\mathrm{obs}}\times\mathscr D_\kappa$, so the corresponding volume-potential map is Hilbert--Schmidt on the force and stress source components. Since the contrast-source construction in~\eqref{eq:physicalsource} is bounded from $\mathcal H^{\kappa}\subset H^1(\mathscr D_\kappa)^3$ into those components, $F:X^{\kappa}\to Y$ is compact.

\emph{Injectivity.}
Let $F\boldsymbol{\mathsf x}^{\kappa}[\boldsymbol w]=\boldsymbol 0$. The associated scattered field has vanishing displacement on $S^{\mathrm{obs}}$; its traction there also vanishes because the free and total problems are driven by the same boundary loading. Boundary Cauchy uniqueness therefore gives $\boldsymbol v^{\kappa}=\boldsymbol 0$ in $\mathscr B\setminus\overline{\mathscr D_\kappa}$. The interior total field and the corresponding background field then form a solution of~\eqref{eq:ITP}, whence $\boldsymbol w=\boldsymbol 0$ and consequently $\boldsymbol{\mathsf x}^{\kappa}=\boldsymbol 0$.

\emph{Dense range.}
For a fixed material configuration $\kappa$, let
$\boldsymbol w^\kappa[\boldsymbol f]$ denote the total field generated by an
admissible boundary traction
$\boldsymbol f\in L^2(S^{\mathrm{obs}})^3$, extended by zero over the
remainder of $\partial\mathscr B$, and let
$\boldsymbol{\mathsf x}^\kappa[\boldsymbol w^\kappa[\boldsymbol f]]
\in X^\kappa$ be the corresponding solution-generated contrast source.
Define the boundary scattered-response operator by
\[
\Lambda^\kappa\boldsymbol f
:=
F\boldsymbol{\mathsf x}^\kappa[
\boldsymbol w^\kappa[\boldsymbol f]]
=
\boldsymbol v^\kappa[\boldsymbol f]\big|_{S^{\mathrm{obs}}},
\qquad
\Lambda^\kappa:
L^2(S^{\mathrm{obs}})^3
\longrightarrow
L^2(S^{\mathrm{obs}})^3 .
\]
By (A2)--(A4), the forward problems are well posed and reciprocity,
together with the co-located full-component acquisition, makes
$\Lambda^\kappa$ self-adjoint. Equivalently,
$\Lambda^\kappa$ is the difference between the Neumann-to-displacement
maps of the composite and background configurations, both of which are
self-adjoint under the stated assumptions.

The continuation and transmission argument used above further gives
$\ker\Lambda^\kappa=\{\boldsymbol 0\}$. Indeed, if
$\Lambda^\kappa\boldsymbol f=\boldsymbol 0$, then the scattered
displacement vanishes on $S^{\mathrm{obs}}$; since the total and free
problems are subject to the same applied traction, the scattered traction
vanishes there as well. Boundary unique continuation therefore gives
$\boldsymbol v^\kappa=\boldsymbol 0$ in
$\mathscr B\setminus\overline{\mathscr D_\kappa}$. The inclusion total
field and the free background field consequently satisfy the homogeneous
transmission problem~\eqref{eq:ITP}, whose nonresonance implies that both
fields vanish in $\mathscr D_\kappa$. Interior unique continuation of the
free field then yields its vanishing throughout $\mathscr B$, and hence
$\boldsymbol f=\boldsymbol 0$.

Since $\Lambda^\kappa$ is self-adjoint and injective,
\[
\overline{\mathcal R(\Lambda^\kappa)}
=
\ker\!\left((\Lambda^\kappa)^*\right)^\perp
=
\ker(\Lambda^\kappa)^\perp
=
L^2(S^{\mathrm{obs}})^3
=
Y.
\]
Moreover, by construction
$\mathcal R(\Lambda^\kappa)\subset\mathcal R(F)$. It follows that
\begin{equation}
Y
=
\overline{\mathcal R(\Lambda^\kappa)}
\subset
\overline{\mathcal R(F)}
\subset
Y,
\qquad\text{and hence}\qquad
\overline{\mathcal R(F)}=Y.
\label{eq:dense-range}
\end{equation}

\paragraph{Implications for inversion}
Since $Y$ is infinite-dimensional and $F$ is compact with dense range, $F$ has infinite rank and its nonzero singular values accumulate at zero. Thus, although injectivity identifies a unique physical source for consistent data, the inverse
$F^{-1}:\mathcal R(F)\to X^{\kappa}$ is unbounded and recovery of increasingly weakly observed source components requires regularization. For example, if
$\boldsymbol{\mathsf y}=F\boldsymbol{\mathsf x}^{\dagger}$ and
$\|\boldsymbol{\mathsf y}^{\delta}-\boldsymbol{\mathsf y}\|_Y\le\delta$,
quadratic Tikhonov regularization gives
\begin{equation}
\boldsymbol{\mathsf x}^{\delta}_{\alpha}
=\operatorname*{arg\,min}_{\boldsymbol{\mathsf x}\in X^{\kappa}}
\left\{
\|F\boldsymbol{\mathsf x}-\boldsymbol{\mathsf y}^{\delta}\|_Y^2
+\alpha\|\boldsymbol{\mathsf x}\|_{X^{\kappa}}^2
\right\}.
\label{eq:tikhonov-physical}
\end{equation}
With a standard convergent parameter choice, e.g.,
$\alpha(\delta)\to0$ and $\delta^2/\alpha(\delta)\to0$ as $\delta\to0$,
the regularized solution converges to the unique exact physical source~\cite{Engl1996Regularization}. In this sense, dense range permits arbitrary approximation in the observation space, injectivity fixes the limiting physical target, and compactness explains the need for regularization.

\paragraph{Physical admissibility of regularized interior fields}
An additional consequence of posing the inverse problem on $X^\kappa$ is
that regularization preserves the governing equation within the inclusion.
Indeed, by the definition of $\mathcal H^\kappa$, every
$\boldsymbol w\in\mathcal H^\kappa$ satisfies the inclusion equation in the
weak sense,
\[
\int_{\mathscr D_\kappa}
(\boldsymbol C_\kappa:\nabla\boldsymbol w):
\nabla\overline{\boldsymbol\phi}\,{\rm d}V
-
\omega^2
\int_{\mathscr D_\kappa}
\rho_\kappa\boldsymbol w\cdot
\overline{\boldsymbol\phi}\,{\rm d}V
=0,
\qquad
\forall\,\boldsymbol\phi\in H_0^1(\mathscr D_\kappa)^3,
\]
where this property passes to the $H^1$-closure in
\eqref{eq:physicalfields}. Consequently, every regularized reconstruction
$\boldsymbol{\mathsf x}_\alpha^\delta\in X^\kappa$ corresponds to an
interior field $\boldsymbol w_\alpha^\delta\in\mathcal H^\kappa$ satisfying
the same governing equation. Thus, suppression of weakly observed
components does not, at the continuum level, destroy physical admissibility
of the reconstructed interior field. It may, however, reduce the sensitivity
of the retained field to individual material parameters and thereby affect
the conditioning of a subsequent material-characterization step.

\paragraph{Learning across material configurations}
For each fixed material configuration $\kappa$, the analysis above
characterizes the inverse problem on the corresponding solution-generated
source space $X^\kappa$. In the learning problem, however, $\kappa$ is not
provided to the network. Instead, the training pairs sample an admissible
family of physical contrast sources
\[
\mathfrak K
\subset
\bigcup_{\kappa} X^\kappa,
\]
and the neural operator seeks a single inverse map over this pooled family.
Such a map can be single-valued only if the following source-identifiability
condition holds:
\[
F\boldsymbol{\mathsf x}_1
=
F\boldsymbol{\mathsf x}_2,
\qquad
\boldsymbol{\mathsf x}_1,\boldsymbol{\mathsf x}_2\in\mathfrak K,
\qquad
\Longrightarrow
\qquad
\boldsymbol{\mathsf x}_1
=
\boldsymbol{\mathsf x}_2.
\]
The source-identifiability condition above is an additional continuum
requirement and does not follow from injectivity of $F|_{X^\kappa}$ for
individual material configurations. Related inverse boundary-value results
show, however, that cross-material uniqueness is available under restricted
but relevant coefficient classes. In particular,~\cite{Beretta2017} established uniqueness and Lipschitz stability for the
simultaneous recovery of the Lam\'e parameters and mass density in
three-dimensional isotropic time-harmonic elasticity when these coefficients
are piecewise constant on a known domain partition, using a local
Dirichlet-to-Neumann map. Their result employs an entire
local boundary-response operator, rather than an individual measured
response, and therefore does not by itself establish the pooled
source-identifiability condition imposed here. It nevertheless provides a
rigorous continuum regime in which distinct material configurations are
distinguishable from boundary data. We accordingly state
source-identifiability explicitly as the additional condition required to
extend the fixed-$\kappa$ inverse from the individual physical source spaces
$X^\kappa$ to the pooled admissible family $\mathfrak K$.

If, in addition, $\mathfrak K$ is compact in the norm topology of the common
ambient space
$L^2(\mathscr D)^3\times L^2(\mathscr D)^{3\times3}$, then continuity of
$F$ and the above identifiability condition imply that
\[
F|_{\mathfrak K}:\mathfrak K\longrightarrow F(\mathfrak K)
\]
possesses a continuous inverse. It is this restricted nonlinear inverse,
rather than the generally unbounded inverse of $F$ on its full range, that
the FNO is intended to approximate from the available training pairs.

\paragraph{Interpretation of the operator-learning formulation}
The role of the boundary-integral representation in the present framework is
not to imply that the inverse operator inherits the
smoothing structure of the forward map. Rather, Eq.~\eqref{eq:BIE} identifies
the underlying scattering problem as a nonlocal map between function spaces
and thereby provides the physical structure of the operator-learning
problem. The analysis above then characterizes when inversion is well defined
on the physically admissible source family: although the inverse of the
compact forward operator is generally unbounded on its full range,
restriction to an identifiable compact family $\mathfrak K$ yields the
continuous inverse
\[
\left(F|_{\mathfrak K}\right)^{-1}:
F(\mathfrak K)\longrightarrow\mathfrak K .
\]
It is this restricted inverse, rather than a formal inversion of the BIE
kernel, that is approximated by the learned neural operator. Universal
approximation results for Fourier neural operators show that continuous
operators on compact subsets of suitable function spaces can be approximated
to arbitrary accuracy by FNO architectures~\cite{Kovachki2021FNOApprox}. The
Fourier parameterization additionally provides an efficient mechanism for
representing the long-range, nonlocal interactions inherent to elastic-wave
propagation. Thus, the BIE supplies the physical operator structure, the preceding analysis specifies
the conditions under which a continuous restricted inverse exists, and the FNO provides a
computational architecture for approximating that inverse from data.

\section{Model problem}\label{MP}

\begin{figure}[tp!]
  \centering
  \includegraphics[width=0.65\textwidth]{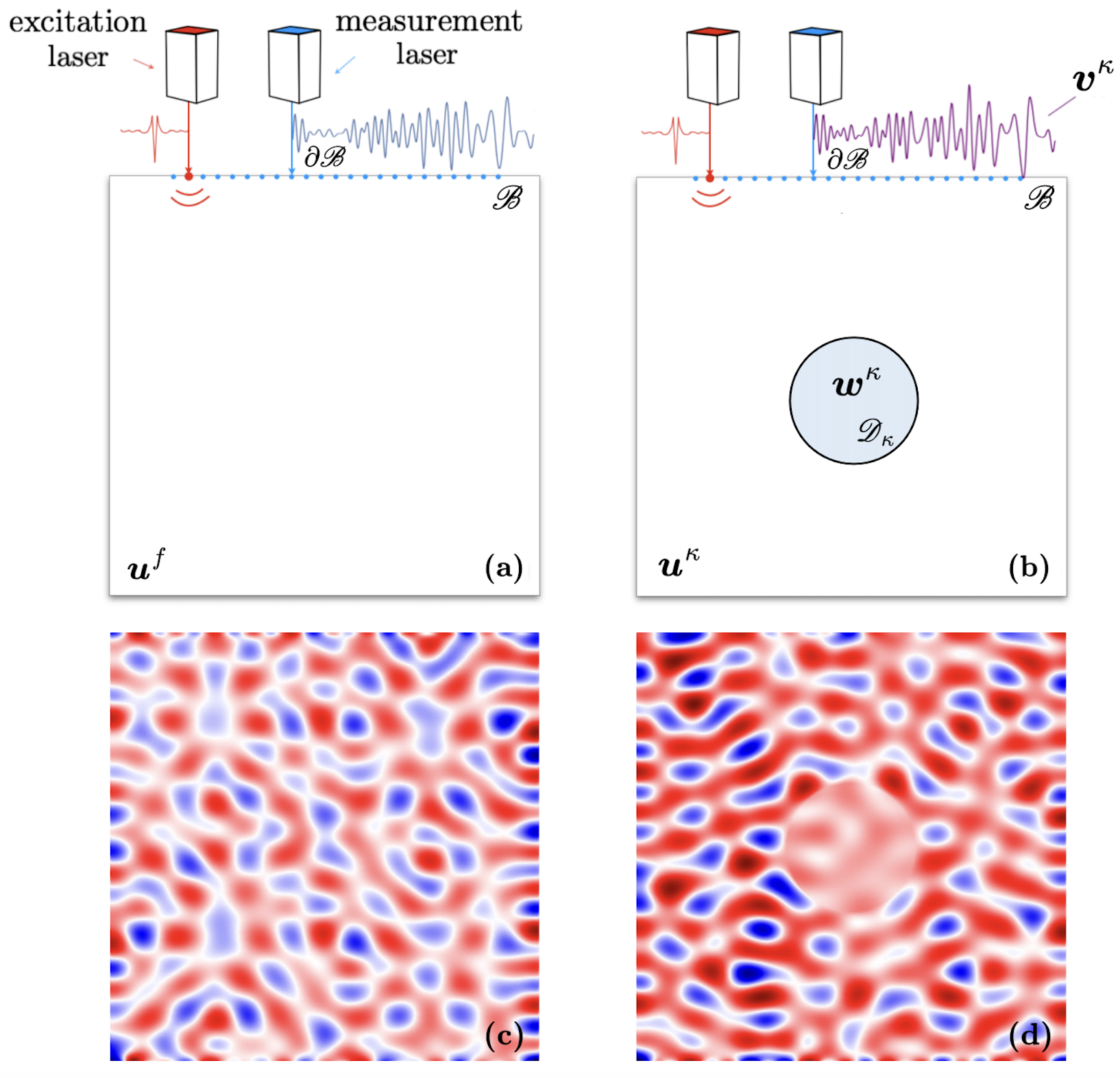}
  \caption{Elastic-wave characterization of a subsurface inclusion.
  (a)~\textit{Reference configuration}: the specimen consists of the known,
  homogeneous and isotropic background $\mathscr B$, excited and observed
  over the boundary surface. The corresponding background displacement
  field is denoted by $\boldsymbol u^f$.
  (b)~\textit{Perturbed configuration}: the specimen contains an inclusion
  $\mathscr D_\kappa\subset\mathscr B$ whose elastic moduli and density differ
  from those of the background. Under the same excitation, the total field
  $\boldsymbol u^\kappa$ is measured on the surface and its restriction to the
  inclusion is denoted by $\boldsymbol w^\kappa$. The scattered response used
  for inversion is
  $\boldsymbol v^\kappa=\boldsymbol u^\kappa-\boldsymbol u^f$.
  (c)~Representative simulated free displacement field $\boldsymbol u^f$ for
  the reference configuration, and
  (d)~representative total displacement field $\boldsymbol u^\kappa$ for the
  perturbed configuration.}
  \label{fig:model_problem1}
\end{figure}

We consider a two-dimensional specialization of the continuum framework
developed in Section~\ref{Mtd} as a controlled proof of concept for the
proposed surface-to-interior reconstruction strategy. The benchmark may be
viewed, for example, as an idealized material-verification problem in which
the location and geometry of a manufactured region are known from design or
prior imaging, while its realized mechanical state remains to be assessed
from remote wave measurements. By fixing the target geometry and sensing
configuration while varying the inclusion material properties, the model
isolates the central task of interest: reconstructing the corresponding
interior fields from surface measurements when the
properties of the embedded region are not known a priori.

The background is a homogeneous and isotropic elastic solid with mass density
$\rho=1$ and Lam\'e parameters $\lambda=0.5$ and $\mu=1$. A circular
inclusion is embedded in the specimen. Its support $\mathscr D_\kappa$ is
assumed to be known and is kept fixed throughout the numerical study. The
index $\kappa$ denotes the inclusion material configuration, characterized by
the constant properties
\[
\boldsymbol m_\kappa
=
\left(
\lambda'_\kappa,\mu'_\kappa,\rho'_\kappa
\right).
\]
The objective of the present benchmark
is to reconstruct the corresponding contrast-weighted interior fields over the
inclusion support from scattered displacement measurements on the boundary.

Figure~\ref{fig:model_problem1} illustrates the testing configuration. For a
given excitation, the reference and perturbed problems produce the fields
$\boldsymbol u^f$ and $\boldsymbol u^\kappa$, respectively. In the
two-dimensional setting, the boundary-integral representation of
Section~\ref{Mtd} may be written as
\begin{equation}
\label{eq:matrixvector}
\begin{aligned}
\frac{1}{2}\boldsymbol v^\kappa
~=~
-\int_{\mathscr D_\kappa}
\underbrace{
\begin{bmatrix}
G_{11,1}+G_{12,2}
&
G_{11,1}
&
G_{12,1}+G_{11,2}
&
G_{12,2}
&
-G_{11}
&
-G_{12}
\\[1.2mm]
G_{21,1}+G_{22,2}
&
G_{21,1}
&
G_{22,1}+G_{21,2}
&
G_{22,2}
&
-G_{21}
&
-G_{22}
\end{bmatrix}
}_{\text{background Green kernel}}
(\boldsymbol\xi,\boldsymbol y)
\\[2.5mm]
\cdot
\underbrace{
\begin{bmatrix}
(\lambda'_\kappa-\lambda)(w^\kappa_{1,1}+w^\kappa_{2,2})
\\[1mm]
2(\mu'_\kappa-\mu)w^\kappa_{1,1}
\\[1mm]
(\mu'_\kappa-\mu)(w^\kappa_{2,1}+w^\kappa_{1,2})
\\[1mm]
2(\mu'_\kappa-\mu)w^\kappa_{2,2}
\\[1mm]
(\rho'_\kappa-\rho)\omega^2 w^\kappa_1
\\[1mm]
(\rho'_\kappa-\rho)\omega^2 w^\kappa_2
\end{bmatrix}
}_{\text{contrast-weighted potentials }\,\boldsymbol\psi^\kappa}
\! (\boldsymbol y)
\,\mathrm dV_{\boldsymbol y}.
\end{aligned}
\end{equation}
Here,
$G_{ij,k}:=\partial G_{ij}/\partial y_k$ and
$w^\kappa_{i,j}:=\partial w^\kappa_i/\partial y_j$, while $\boldsymbol G(\boldsymbol\xi,\boldsymbol y)$ is the
two-dimensional Green displacement tensor of the known background domain.
Consequently, the Green kernel in Eq.~\eqref{eq:matrixvector} is determined by
the known background, probing frequency, and boundary conditions, while the
target support specifies the domain of integration.

The six entries of $\boldsymbol\psi^\kappa$ provide a convenient constitutive
representation of the physical contrast source introduced in Section~\ref{Mtd}.
Specifically, the inertial contrast and stress contrast may be assembled as
\[
\boldsymbol q^\kappa
=
\begin{bmatrix}
\psi^\kappa_5\\
\psi^\kappa_6
\end{bmatrix},
\qquad
\boldsymbol\tau^\kappa
=
\begin{bmatrix}
\psi^\kappa_1+\psi^\kappa_2 & \psi^\kappa_3\\
\psi^\kappa_3 & \psi^\kappa_1+\psi^\kappa_4
\end{bmatrix},
\]
so that the two-dimensional counterpart of the Section~3 contrast source is
\[
\boldsymbol{\mathsf x}^\kappa
=
\left[
\boldsymbol q^\kappa,
-\boldsymbol\tau^\kappa
\right].
\]
Thus, $\boldsymbol\psi^\kappa$ should not be interpreted as a collection of
independent arbitrary volume sources; rather, its components are generated by
the same physically admissible interior field and provide the six output
channels used in the numerical implementation.

\begin{rem}[Separation of constitutive response and background propagation]
Let $\mathcal A$ denote the linear observation operator represented by
Eq.~\eqref{eq:matrixvector}, with the boundary prefactor absorbed into its
definition. For a prescribed excitation, let
$\Phi(\boldsymbol m_\kappa)$ denote the physically generated
contrast-weighted potentials associated with material configuration $\kappa$.
Then,
\[
\boldsymbol m_\kappa
\;\xrightarrow{\ \Phi\ }\;
\boldsymbol\psi^\kappa
\;\xrightarrow{\ \mathcal A\ }\;
\boldsymbol v^\kappa,
\qquad
\boldsymbol v^\kappa
=
\mathcal A\Phi(\boldsymbol m_\kappa).
\]
Here, $\Phi$ contains the dependence on the inclusion properties through the
resulting interior total field, whereas $\mathcal A$ describes propagation of
the corresponding contrast source through the known background to the
observation aperture.
\end{rem}

Accordingly, the supervised operator-learning problem considered here is
\[
\boldsymbol v^{\kappa}\big|_{S^{\mathrm{obs}}}
\;\longmapsto\;
\boldsymbol\psi^{\kappa},
\]
where the input is the measured scattered displacement field on the accessible
boundary and the output is the six-component contrast-weighted interior field
defined in Eq.~\eqref{eq:matrixvector}. This constitutes the finite-dimensional numerical realization of the restricted
inverse introduced in Section~\ref{Mtd}. Once the interior fields are recovered, the corresponding material properties
may in principle be inferred in a subsequent characterization step, for example
through full-field inversion strategies such as those developed
in~\cite{xu2023}, or through direct inversion of the reconstructed
contrast-source fields themselves.

\subsection{Simulation Setup and Data Generation}

The specimen is a two-dimensional square domain $\mathscr B$ with side length
\[
L=10\lambda_s,
\]
where $\lambda_s$ denotes the shear wavelength of the background material.
The angular frequency is fixed at $\omega=3.91$, giving
\[
\lambda_s
=
\frac{2\pi\sqrt{\mu/\rho}}{\omega}
=
1.61.
\]
All quantities used in the numerical model are dimensionless. The top boundary serves as the common excitation and observation aperture
$S^{\mathrm{obs}}$. In each simulation, a harmonic point excitation is applied
at one location on this boundary, while the remaining boundary is
traction-free. The scattered displacement response is evaluated at
200 uniformly spaced sensor locations along the same top boundary, providing
a single-sided acquisition configuration. Both in-plane displacement
components are retained in the surface data.

Synthetic data are generated using a suite of FreeFem++~\cite{Hech2012}
scripts that coordinate mesh generation, boundary excitation, and solution of
the time-harmonic elastodynamic problem. Every simulation contains the same
circular inclusion support, centered within $\mathscr B$ and having radius
$1.5\lambda_s$.

Both the background and the inclusion are homogeneous and isotropic; only the
inclusion material properties vary between configurations.

The admissible material set used for the benchmark consists of the Cartesian
product
\[
\lambda'_\kappa
\in
\{0.05,\,2.5,\,5.0\},
\qquad
\mu'_\kappa
\in
\{0.1,\,5.0,\,10.0\},
\qquad
\rho'_\kappa
\in
\{0.05,\,0.1,\,10.0\},
\]
yielding $27$ distinct material configurations,
$\kappa=1,\ldots,27$.

For each material configuration, $50$ simulations are performed using
different source locations along the top boundary. Denoting the excitation
index by $s=1,\ldots,50$, the complete dataset therefore contains
\[
27\times50=1350
\]
input--output pairs of the form
\[
\left(
\boldsymbol v^{\kappa,s}\big|_{S^{\mathrm{obs}}},
\boldsymbol\psi^{\kappa,s}
\right), \qquad \kappa=1,\ldots,27, \qquad s=1,\ldots,50.
\]
The measured scattered fields constitute the network inputs,
and the corresponding six contrast-weighted interior fields defined in
Eq.~\eqref{eq:matrixvector} constitute the supervised targets.

The preprocessing and normalization used for neural-operator training are
specified together with the implementation and training protocol in
Section~\ref{IR}.

\section{Implementation Results}\label{IR}

\subsection{Model Architecture}

The learning framework employs a one-dimensional Fourier Neural Operator
(FNO) to map the measured scattered displacement field
$\boldsymbol v^\kappa$ to the six-component contrast-weighted interior field
$\boldsymbol\psi^\kappa$ defined in Eq.~\eqref{eq:matrixvector}. The network
thus provides a finite-dimensional approximation of the restricted inverse
introduced in Section~\ref{Mtd} for the model problem of Section~\ref{MP}.

\begin{figure}[bp!]
\centering
\begin{tikzpicture}[scale=0.95, transform shape,
    font=\normalsize,
    block/.style = {draw, minimum width=1.4cm, minimum height=1.2cm, align=center},
    tallblock/.style = {draw, fill=gray!60, minimum width=1.2cm, minimum height=2.4cm, rounded corners=3pt},
    wideblock/.style = {draw, minimum width=2.5cm, minimum height=1.2cm},
    op/.style = {draw, circle, minimum size=1.2cm},
    arrow/.style = {->, >=Stealth, thick},
    dashedline/.style = {thick, dashed},
    annot/.style = {font=\scriptsize, align=center}
]

\node[block] (v) {$\boldsymbol{v}^{\kappa}$};
\node[block, right=1.5cm of v] (P) {$\text{FC}_{\text{lift}}$};
\node[tallblock, right=1.5cm of P] (L1) {$L_1$};
\node[tallblock, right=1.5cm of L1] (LT) {$L_4$};
\node[block, right=1.5cm of LT] (Q) {$\text{FC}_{\text{project}}$};
\node[block, right=1.5cm of Q] (w) {$\hat{\boldsymbol{\psi}^{\kappa}}$};

\node[anchor=south, xshift=0.9cm, yshift=0.4cm, draw=gray, thick, inner sep=2pt] (inputimg) at (v.north) {\includegraphics[width=3cm]{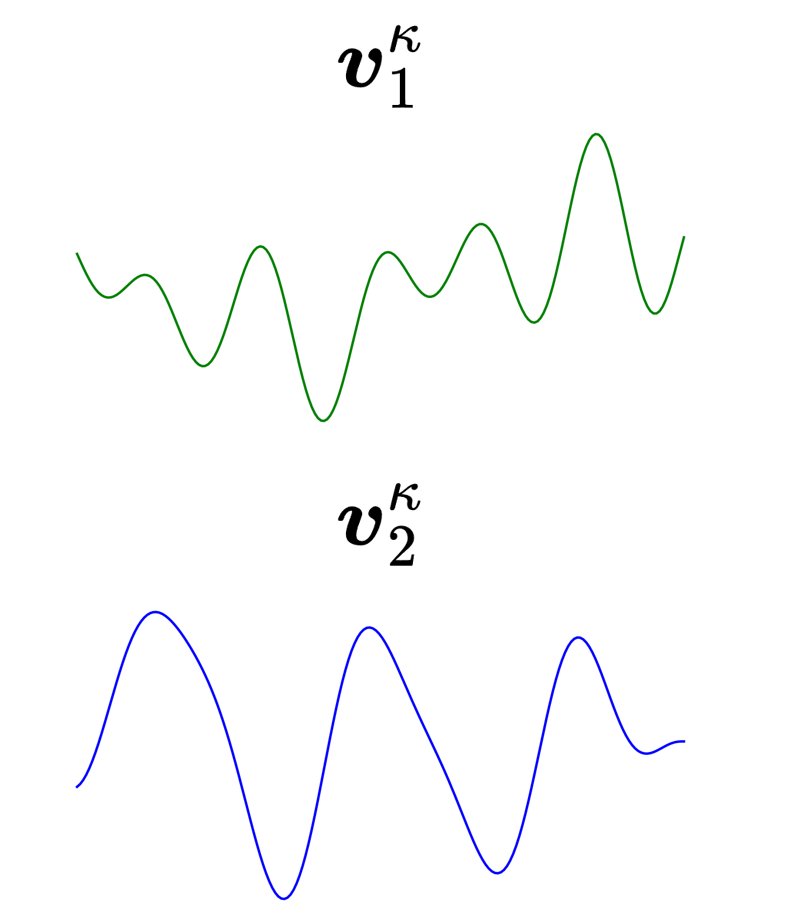}};
\node[anchor=south, xshift=-1.9cm, yshift=0.4cm, draw=gray, thick, inner sep=2pt] (outputimg) at (w.north) {\includegraphics[width=5cm]{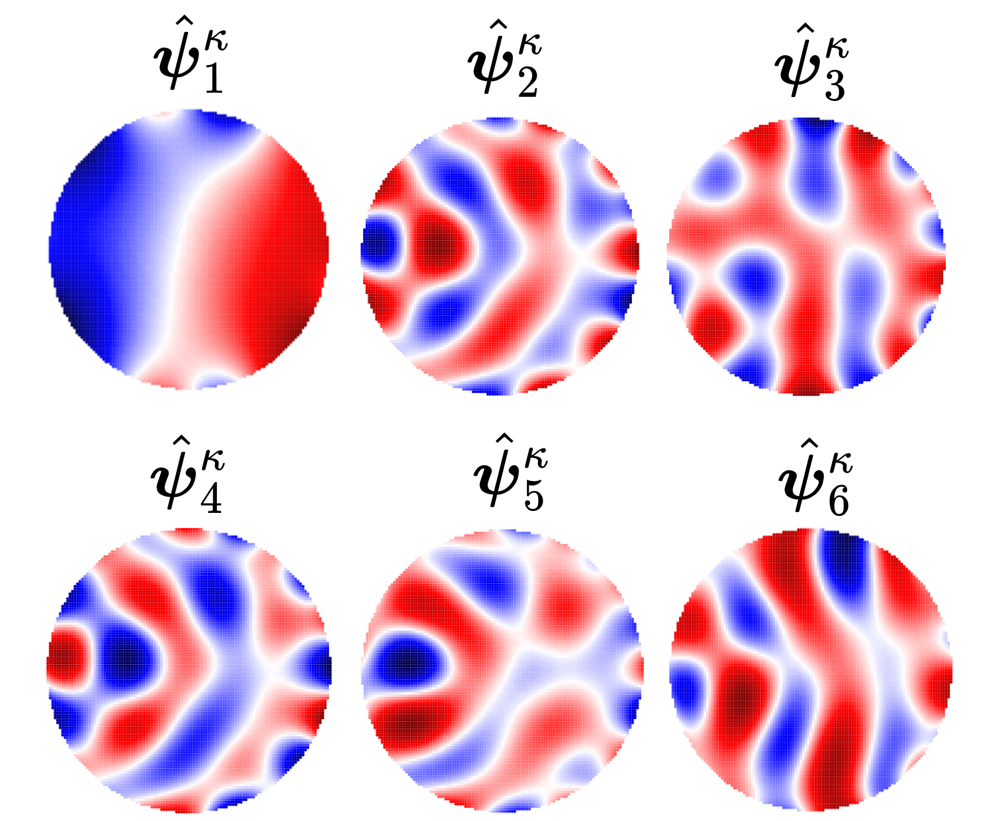}};

\draw[dashedline] (inputimg.south) -- (v.north);
\draw[dashedline] (outputimg.south) -- (w.north);

\node at ($(L1)!0.5!(LT)$) {\huge $\cdots$};
\draw[arrow] (v) -- (P);
\draw[arrow] (P) -- (L1);
\draw[arrow] (LT) -- (Q);
\draw[arrow] (Q) -- (w);

\node[below=0.3cm of v] {input};
\node[below=0.3cm of P] {lifting};
\node[above=1.5cm of $(L1)!0.5!(LT)$] {Fourier layers};
\node[below=0.3cm of Q] {projection};
\node[below=0.3cm of w] {output};

\coordinate (start) at ($(P.south) + (-1.3,-3)$);

\node[wideblock] (v0) at (start) {$\boldsymbol{v}_0$};
\node[wideblock, right=1.5cm of v0] (fft) {$\mathcal{F}^{-1}(\hat{W} \cdot \mathcal{F}(\boldsymbol{v})) + b$};
\node[op, right=1.5cm of fft] (plus) {$+$};
\node[wideblock, right=1.4cm of plus] (sigma) {ReLU};
\node[wideblock, below=1.5cm of fft] (W) {$\text{FC}_{\text{local}}$};

\draw[arrow] (v0) -- (fft);
\draw[arrow] (fft) -- (plus);
\draw[arrow] (plus) -- (sigma);
\draw[arrow] (v0.south) |- (W);
\draw[arrow] (W) -| (plus.south);

\node[draw=gray, thick, fit={(v0) (fft) (plus) (sigma) (W)}, inner sep=0.4cm, label=below:{\normalsize Fourier layer (per block)}] (box) {};
\draw[dashedline] (L1.south) -- ($(box.north)+(-1.63,0)$);
\end{tikzpicture}
\caption{
Architecture of the Fourier Neural Operator (FNO). 
The model maps the input field $\boldsymbol{v}^\kappa$ to the predicted output $\hat{\boldsymbol{\psi}^\kappa}$ through a lifting layer (fully connected), a sequence of Fourier layers, and a projection layer. 
Each Fourier layer consists of a global spectral convolution in the Fourier domain combined with a local feedforward network, followed by a nonlinearity (ReLU). 
The internal structure of a single Fourier layer is illustrated in the bottom block. 
Example input and output fields are visualized above the input and output blocks, respectively.
}
\label{fig:fno-architecture}
\end{figure}

Although the underlying elastodynamic problem is two-dimensional, the network
is implemented using a one-dimensional FNO. This choice follows the discrete
representation adopted in the present study: the scattered displacement data
are sampled at uniformly spaced sensors along the top boundary, forming a
one-dimensional measurement sequence, while each of the six target fields is
evaluated on a fixed grid within the inclusion and stored as a one-dimensional
vector using a fixed ordering. The resulting implementation therefore operates
on one-dimensional representations of the measured boundary data and the
reconstructed interior fields.

The model architecture consists of three main components:

\begin{enumerate}

    \item \textbf{Lifting layer:}
    A fully connected layer maps the input measurements to a latent
    representation with $w=64$ channels, which is then arranged for
    one-dimensional spectral processing.

    \item \textbf{Fourier layers:}
    A sequence of four Fourier layers operates on the latent representation using
$m=32$ retained Fourier modes. In each layer, the input is transformed to
    Fourier space, multiplied by learnable complex-valued spectral weights,
    and transformed back to the physical representation. The resulting global
    spectral contribution is combined with a local pointwise transformation
    and passed through a ReLU activation, as illustrated in
    Fig.~\ref{fig:fno-architecture}.

    \item \textbf{Projection layer:}
    The encoded representation is mapped through the final projection stage
    to the predicted six-component field
    $\hat{\boldsymbol\psi}^{\kappa}$ over the discretized inclusion support.

\end{enumerate}

\begin{algorithm}[H]
\caption{One-Dimensional Fourier Neural Operator Architecture}
\label{alg:FNO}
\begin{algorithmic}

\REQUIRE Discretized scattered surface data $\boldsymbol v^\kappa$
\ENSURE Predicted contrast-weighted field
$\hat{\boldsymbol\psi}^{\kappa}\in\mathbb{R}^{N_D\times 6}$,
where $N_D$ is the number of grid points over the inclusion support

\vspace{1mm}
\STATE \textbf{1. Lifting step}
\STATE \quad
$\boldsymbol z_0
\gets
\mathrm{FC}_{\mathrm{lift}}(\boldsymbol v^\kappa)$

\vspace{1mm}
\STATE \textbf{2. Fourier layers}
\FOR{$\ell=1$ to $L=4$}
    \STATE \quad
    $\hat{\boldsymbol z}_{\ell-1}
    \gets
    \mathcal F(\boldsymbol z_{\ell-1})$

    \STATE \quad Retain $m$ Fourier modes and apply learnable spectral weights

    \STATE \quad
    $\tilde{\boldsymbol z}_{\ell}
    \gets
    \mathcal F^{-1}
    \!\left(
    \hat W_{\ell}\cdot
    \hat{\boldsymbol z}_{\ell-1}
    \right)$

    \STATE \quad
    $\boldsymbol z_{\ell}
    \gets
    \mathrm{ReLU}
    \!\left(
    \tilde{\boldsymbol z}_{\ell}
    +
    \mathrm{FC}_{\mathrm{local},\ell}
    (\boldsymbol z_{\ell-1})
    \right)$
\ENDFOR

\vspace{1mm}
\STATE \textbf{3. Projection step}
\STATE \quad
$\hat{\boldsymbol\psi}^{\kappa}
\gets
\mathrm{FC}_{\mathrm{project}}(\boldsymbol z_L)$

\end{algorithmic}
\end{algorithm}

The combination of spectral and local transformations provides a flexible
representation of the nonlocal dependence between the boundary measurements
and the interior contrast-weighted fields. Once trained, the network evaluates
this learned inverse map directly from the measured surface data, providing
rapid reconstruction without solving an explicit inverse problem for each new
sample.

\subsection{Training and Evaluation}

For each material configuration $\kappa=1,\ldots,27$, simulations are performed
for $s=1,\ldots,50$ prescribed excitations, yielding a total of $1350$ samples.
Each sample consists of normalized scattered displacement measurements
$\boldsymbol v^{\kappa,s}$ recorded at $200$ sensor locations and the
corresponding contrast-weighted field
$\boldsymbol\psi^{\kappa,s}\in\mathbb R^{10293\times 6}$ over the inclusion
support.

To assess generalization across material configurations, the dataset is
partitioned by configuration rather than by individual samples. All excitations
associated with a held-out configuration are assigned together to the validation
or test set and are therefore excluded from training. The reported test errors
thus measure performance on material configurations not encountered during
model fitting, within the admissible family represented by the dataset.
Prior to training, each numerical experiment is normalized independently to
place the input and target fields on a comparable scale across the dataset.

\begin{figure}[tp!]
    \centering
    \includegraphics[width=0.5\textwidth]{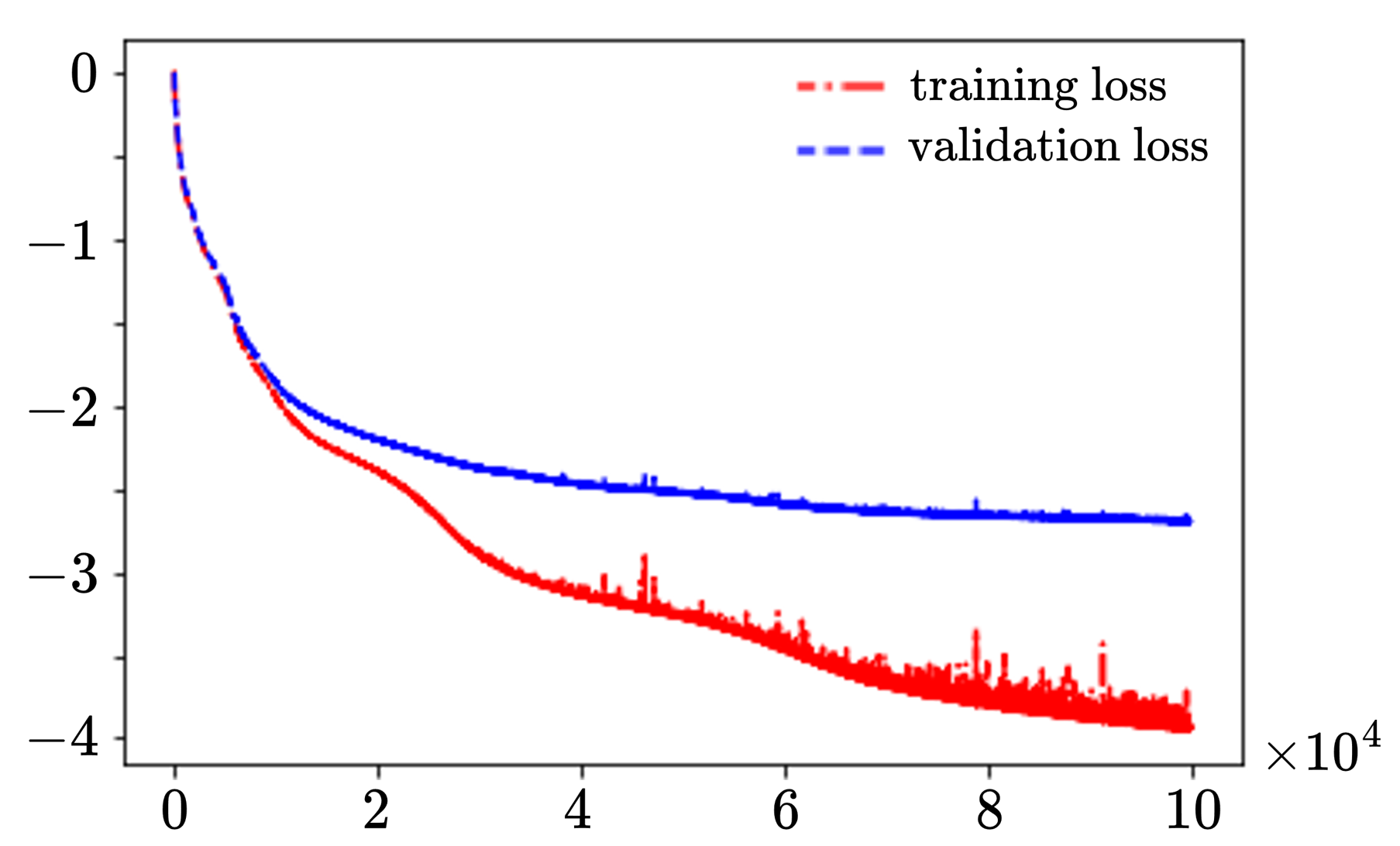}
    \caption{$\log_{10}$ of the training and validation losses versus the number
of epochs $N_e$.}
    \label{fig:loss_plot}
\end{figure}

Training was performed on an NVIDIA RTX 3080 GPU using PyTorch~\cite{PyT2019}.
The model was optimized using the Adam optimizer with a batch size of 128, a
learning rate of $2\times10^{-4}$, and mean squared error (MSE) as the loss
function. Training was continued for $100{,}000$ epochs using a fixed training
horizon to ensure that the optimization reached a stable asymptotic regime.
As shown in Fig.~\ref{fig:loss_plot}, most of the reduction in both the
training and validation losses occurs during the earlier stages of training,
followed by a slower decrease in the validation loss over the remaining
epochs.

Training and validation losses were recorded throughout optimization, while
final predictive performance was assessed on the held-out material
configurations. The reconstructed contrast-weighted fields were evaluated using
the relative $L^2$ error together with spatially resolved pointwise error maps.
The following section compares prediction errors across the training,
validation, and test sets and examines the predicted and reference fields for
a representative held-out test sample.

\subsection{Neural Operator Prediction Results}
\begin{figure}[tp!]
    \centering
    \includegraphics[width=1\textwidth]{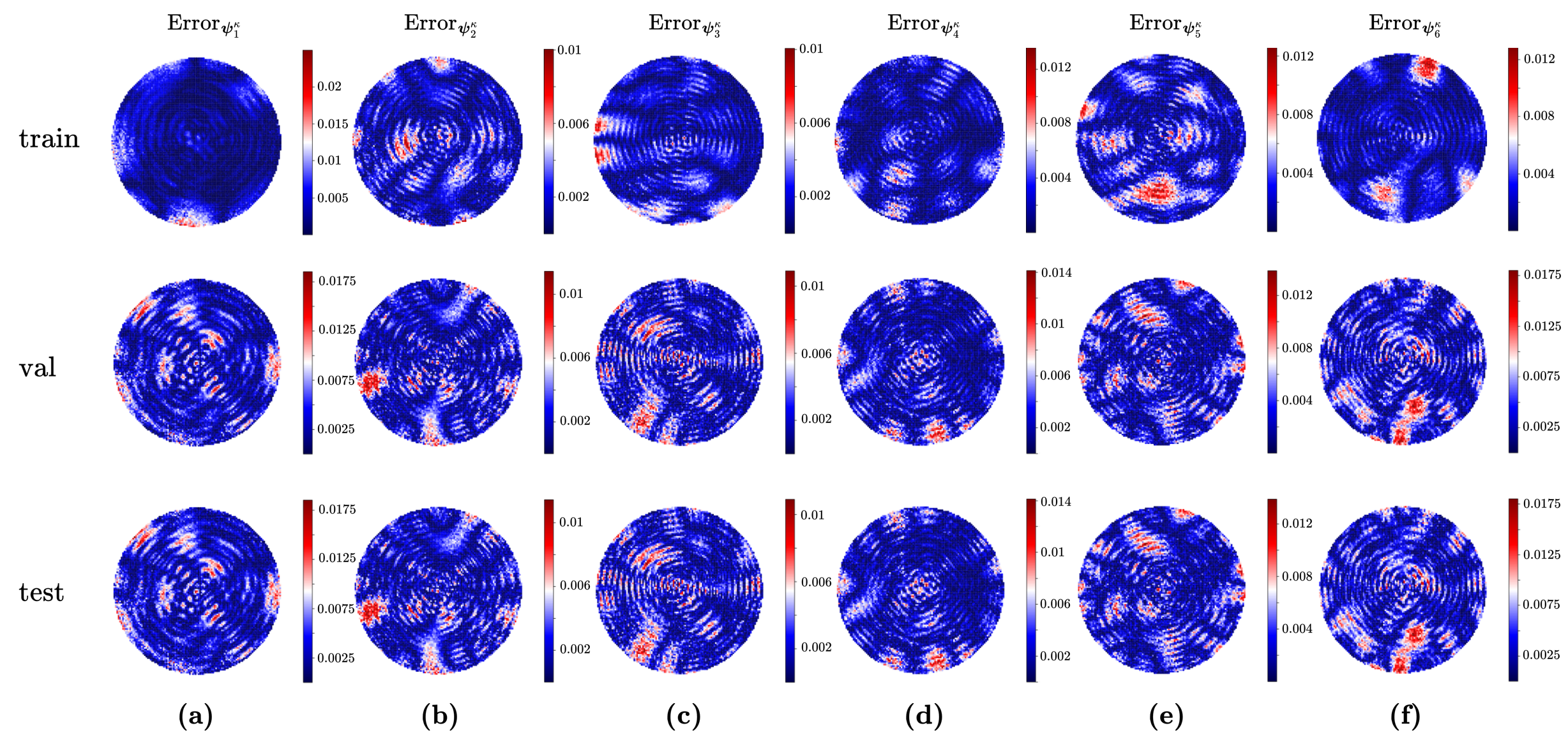}
    \caption{Pointwise absolute prediction errors for the six components
    $\psi_i^{\kappa,s}$, $i=1,\ldots,6$, for representative samples from the
    training, validation, and held-out test sets (rows from top to bottom).
    Each column corresponds to one component of the contrast-weighted field.}
    \label{fig:error_comparison}
\end{figure}

Figure~\ref{fig:error_comparison} compares representative pointwise absolute
error maps for samples from the training, validation, and held-out test sets
across all six components of $\boldsymbol\psi^\kappa$. The analysis below
focuses on the held-out test set, which provides the relevant measure of
generalization to material configurations not used for model fitting.

\textbf{Error metric.}
Prediction accuracy on the held-out test set is quantified using the relative
$L^2$ error. 
For each test sample $(\kappa,s)$ and field component $i=1,\ldots,6$, the
relative $L^2$ error is defined as
\[
\varepsilon_{i,\mathrm{rel}}^{\kappa,s}
=
\frac{
\left\|
\hat{\boldsymbol\psi}_i^{\kappa,s}
-
\boldsymbol\psi_i^{\kappa,s}
\right\|_2
}{
\left\|
\boldsymbol\psi_i^{\kappa,s}
\right\|_2
},
\]
where the norm is taken over the spatial grid points within the inclusion
support.

Across all field components and held-out test samples, the average, maximum,
and minimum relative errors are
\[
\varepsilon_{\mathrm{rel}}^{\mathrm{avg}} = 0.0158,
\qquad
\varepsilon_{\mathrm{rel}}^{\mathrm{max}} = 0.0606,
\qquad
\varepsilon_{\mathrm{rel}}^{\mathrm{min}} = 0.0058,
\]
corresponding to $1.58\%$, $6.06\%$, and $0.58\%$, respectively. These results
indicate accurate reconstruction of the contrast-weighted fields for material
configurations withheld from training within the parameter family considered
in this benchmark.

\begin{figure}[tp!]
    \centering
    \includegraphics[trim=0pt 10pt 10pt 0pt, clip,
    width=0.65\textwidth]{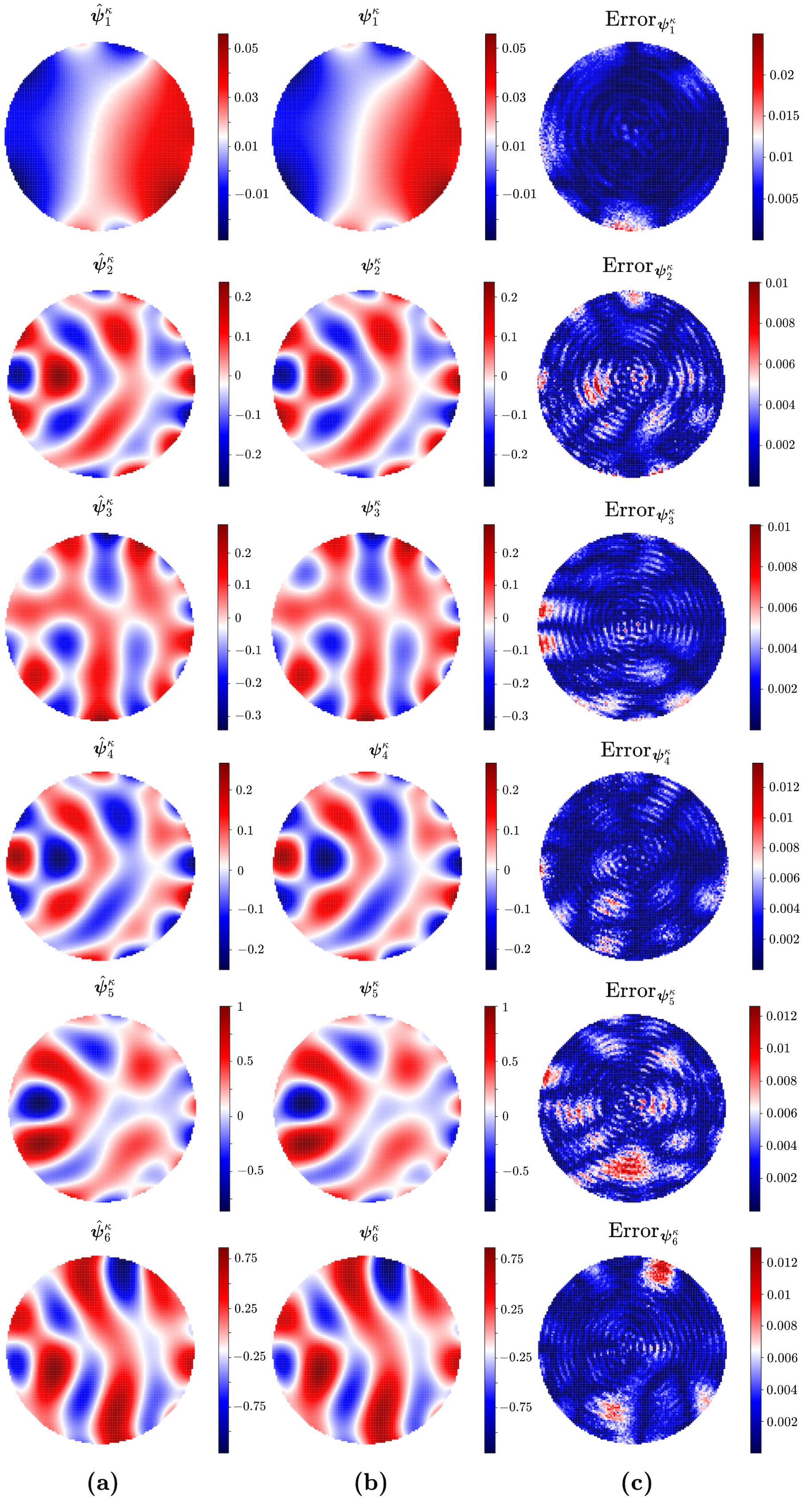}
    \caption{Predicted fields $\hat{\psi}_i^{\kappa,s}$, column (a), and
    reference fields $\psi_i^{\kappa,s}$, column (b), for
    $i=1,\ldots,6$ using a representative held-out test sample.
    Column (c) shows the corresponding normalized pointwise error maps.}
    \label{fig:test_results_plot_term123456}
\end{figure}

\textbf{Visual accuracy.}
Figure~\ref{fig:test_results_plot_term123456} compares the predicted and
reference fields for a representative held-out test sample. For each component
$i=1,\ldots,6$, the normalized pointwise error is defined as
\[
e_i^{\kappa,s}(\boldsymbol y)
=
\frac{
\left|
\hat{\psi}_i^{\kappa,s}(\boldsymbol y)
-
\psi_i^{\kappa,s}(\boldsymbol y)
\right|
}{
\displaystyle
\max_{\boldsymbol y\in\mathscr D_\kappa}
\left|
\psi_i^{\kappa,s}(\boldsymbol y)
\right|
}.
\]
Unlike the relative $L^2$ metric above, this quantity resolves the spatial
distribution of the prediction error for each reconstructed field component.

For the representative held-out sample, the predicted fields reproduce the
principal amplitudes and spatial patterns of all six contrast-weighted
components, with the remaining discrepancies localized in the corresponding
error maps. Together with the aggregate test errors reported above, these
results demonstrate accurate reconstruction for material configurations
withheld from training within the parameter family considered here.

\section{Discussion}\lb{DC}

\textbf{Interpretation of Key Findings.}
The proposed 1D Fourier Neural Operator (FNO) achieved an average relative
$L^2$ test error of $1.58\%$ across all field components and held-out test
samples, with componentwise errors ranging from $0.58\%$ to $6.06\%$. These results demonstrate
that the learned operator can accurately reconstruct the contrast-weighted
interior fields from surface displacement measurements for material
configurations not encountered during training, within the parameter family
considered in this study. The representative reconstructions further show that
the model captures the principal amplitudes and spatial patterns of all six
components of $\boldsymbol{\psi}^{\kappa}$.

\textbf{Advantages of the Framework.}
A principal computational advantage of the proposed framework is the
amortization of the inverse problem: the cost of learning the inverse map is
incurred during training, whereas subsequent surface measurements are mapped
directly to the corresponding contrast-weighted interior fields. Thus, once
trained, the FNO does not require iterative solution of an inverse problem or
explicit evaluation of the background Green tensor for each new sample.
Moreover, a single learned operator is applied across the material
configurations in the admissible family without providing the unknown
inclusion properties as network inputs.

\textbf{Limitations and Assumptions.}
The numerical validation is deliberately restricted to a controlled benchmark
consisting of a homogeneous isotropic background and a single homogeneous
isotropic inclusion with fixed, known support. The sensing configuration and
probing frequency are also fixed, and the training data are synthetic and
noise-free. Accordingly, the reported generalization concerns material
configurations withheld from training within the finite parameter family
considered here, rather than arbitrary inclusions or acquisition conditions.
A further limitation is that, although the training targets are generated from
the physically admissible source spaces identified in Section~\ref{Mtd}, the
present FNO architecture does not explicitly enforce that a finite-network
prediction lies exactly in $X^\kappa$ or, across configurations, in the pooled
family $\mathfrak K$.

\textbf{Physical Interpretation.}
The boundary-integral formulation separates background wave propagation from
the inclusion-dependent generation of contrast sources. For the fixed
background and sensing configuration considered here, the same observation
operator maps the physically generated contrast-weighted field
$\boldsymbol{\psi}^{\kappa}$ to the measured scattered field
$\boldsymbol{v}^{\kappa}$. Although this forward operator is compact and its inverse is generally ill posed on its full range, restriction to an
identifiable compact admissible family yields a continuous inverse. The FNO is therefore interpreted as an approximation of
this restricted inverse, mapping surface observations to physically meaningful
interior contrast fields rather than as an inversion of the Green-function
kernel itself.

\textbf{Applications and Future Directions.}
Several extensions follow naturally from the present study. These include
heterogeneous or anisotropic media, more complex target geometries, variable
sensing configurations, and the incorporation of measurement noise and
experimental data. A particularly important next step is the subsequent
recovery of material properties from the reconstructed contrast-weighted
fields, for example through full-field characterization or related direct inversion
procedures.

Another direction is to incorporate physical admissibility more explicitly
into the learned inverse. This could be achieved by parameterizing the network
output through solution-generated interior fields, projecting unconstrained
predictions onto the admissible source space, or augmenting the training
objective with weak-form governing-equation and constitutive-consistency
residuals. In the present cross-configuration setting, such constraints would
need to be formulated over the pooled admissible family $\mathfrak K$.

The longer-term objective is to test whether the same restricted
surface-to-interior inversion strategy remains effective under the more
challenging acquisition and material conditions encountered in applications
such as geophysical sensing, nondestructive evaluation, and medical ultrasound.
\section{Conclusion}\lb{CC}

This work develops a BIE-guided neural-operator framework for targeted
surface-to-interior reconstruction of elastodynamic fields from surface
measurements. Rather than inverting for material properties throughout the
full domain, the approach reconstructs the interior wavefield needed
to characterize a prescribed subsurface region. It thereby bridges remote
waveform sensing and full-field material characterization. 

The boundary-integral formulation exposes, for a fixed background and sensing
configuration, a common observation operator linking physically admissible
interior sources to surface data. The analysis establishes the key operator
properties governing inversion for each fixed material configuration,
clarifying both uniqueness and the ill-posedness of unrestricted recovery.
Extending this structure across material configurations requires an additional
identifiability condition; when this condition holds over a compact admissible
family, a single continuous restricted inverse is obtained. This restricted
inverse then provides the mathematical object approximated by the FNO,
directly linking the continuum analysis to a reusable computational map for
surface-to-interior prediction in place of repeated inversion.

The numerical study provides a controlled proof of concept in two-dimensional
elastodynamics. For material configurations withheld from training within the
prescribed family, the FNO reconstructs the six contrast-weighted interior-field
components with an average relative $L^2$ error of $1.58\%$. The predicted
fields reproduce the principal amplitudes and spatial patterns of the reference
solutions, while the trained operator maps surface measurements directly to the
interior fields without receiving the unknown inclusion properties as inputs.

Natural extensions include heterogeneous and anisotropic targets, broader
target geometries and sensing configurations, and noisy and experimental
measurements. A further objective is to couple the reconstructed interior
fields to downstream material-property recovery, advancing the framework
toward a complete targeted subsurface characterization strategy.

\section*{CRediT authorship contribution statement}

\textbf{Fatemeh Pourahmadian:}
Conceptualization, Methodology, Formal analysis, Investigation, Writing -- original draft,
Writing -- review \& editing, Supervision, Project administration,
Funding acquisition.

\textbf{Yang Xu:}
Methodology, Software, Investigation, Data curation, Validation,
Visualization, Writing -- original draft, Writing -- review \& editing.

\section*{Acknowledgments} 

This study was funded by the National Science Foundation (Grant No.~1944812). This work deployed resources from the University of Colorado Boulder Research Computing Group, which is supported by the National Science Foundation (awards ACI-1532235 and ACI-1532236), the University of Colorado Boulder, and Colorado State University. Special thanks are due to Kevish Napal for facilitating the use of FreeFem++ code developed as part of~\citep{pour2022} for elastodynamic simulations.

\bibliography{paper3bib}

\end{document}